\documentclass{article}

\usepackage{arxiv_preprint}
\usepackage{times}

\usepackage[utf8]{inputenc}
\usepackage[T1]{fontenc}
\usepackage{hyperref}
\usepackage{url}
\usepackage{booktabs}
\usepackage{amsfonts}
\usepackage{nicefrac}
\usepackage{microtype}
\usepackage{xcolor}
\usepackage{graphicx}
\usepackage{multirow}
\usepackage{array}
\usepackage{makecell}
\usepackage{enumitem}
\usepackage{caption}
\usepackage{subcaption}
\usepackage{xspace}
\usepackage{flafter}
\usepackage[section]{placeins}
\usepackage{longtable}
\usepackage{tabularx}
\usepackage{amsmath, amssymb}
\hypersetup{
  colorlinks=true,
  linkcolor=blue!60!black,
  citecolor=blue!60!black,
  urlcolor=blue!60!black,
}

\newcommand{\bench}{AgenticVBench Pro\xspace}
\newcommand{\vone}{AgenticVBench\xspace}

\title{\bench: Can AI Agents Deliver Real Post-Production Jobs\\in Professional Apps?}

\author{%
  Zongheng Cao$^{1}$ ~~Xiatao Sun$^{2}$ ~~Jiaxuan Luo$^{3}$ ~~Chong Peng$^{4}$ ~~Su Wang$^{5}$ \\
  {\bfseries Chang Shi$^{6}$ ~~Pengcheng Xu$^{7}$ ~~Pin Qian$^{8}$ ~~Yiqing Yang$^{9}$ ~~Kuan Zhang$^{10}$} \\
  {\bfseries Shengjun Zhang$^{10}$ ~~Xin Luo$^{11}$ ~~Yingjie Zhao$^{12}$ ~~Yuan Gao$^{13}$ ~~Yufei Zhao$^{14}$} \\
  {\bfseries Yingshuo Wang$^{15}$ ~~Michelle Wang$^{16}$ ~~Yiming Si$^{17}$ ~~Xinyu Hu$^{1}$\thanks{Corresponding author: \texttt{team@philolabs.ai}}} \\[4pt]
  $^{1}$Philo Labs~~ $^{2}$Yale University~~ $^{3}$Waymo~~ $^{4}$Microsoft~~ $^{5}$Carnegie Mellon University \\
  $^{6}$University of Texas at Austin~~ $^{7}$University of California, Irvine~~ $^{8}$Meta \\
  $^{9}$University of Virginia~~ $^{10}$Tsinghua University~~ $^{11}$University of Michigan~~ $^{12}$Trine University \\
  $^{13}$University of Wisconsin, Madison~~ $^{14}$Stanford University \\
  $^{15}$University of California, Berkeley~~ $^{16}$Asymmetry Games~~ $^{17}$Picsi Production
}

\begin{document}

\maketitle

\begin{abstract}
Editors, colorists, and sound designers work inside post-production apps, on real client projects, under deadlines, yet agentic video benchmarks mostly test agents in a command line or score single steps in an app. We introduce \textbf{\bench}: 53 complete post-production tasks from real productions, each graded against the edit the client released, with partial credit for each post-production skill. Agents work in CapCut, DaVinci Resolve, Premiere Pro, and Kdenlive as computer-use agents that act through the app's GUI and a command line (GUI + CLI). In a blind study, professional editors rank agents as our graders do (Spearman 0.97). We evaluate 12 frontier coding agents in their native harnesses and compare them with three video agents built into Luma, Runway, and Descript. Four agents deliver acceptable edits, and the best averages 0.39 on creator and brand videos, where the released edit scores 1.0. Agents complete the task but miss the craft: they score well on what a brief can state and a meter can confirm, and worst on where each cut lands. They measure their edit but cannot watch or hear it, because no harness we tested plays the edit back; a command line beside the app raises two of the three agents we ablated by about 0.1 through such measurements. Video-specific harnesses do not yet show an advantage over coding harnesses, which reach speech, sound, and picture through code. By evaluating models together with their harnesses, \bench tracks progress toward agents for real post-production. Benchmark website: \url{https://agenticvbench.com}.
\end{abstract}

%%%%%%%%%%%%%%%%%%%%%%%%%%%%%%%%%%%%%%%%%%%%%%%%%%%%%%%%%%%%%%%%%%%%%%%%%%%%%%%%
\section{Introduction}
\label{sec:intro}

\begin{quote}
\itshape ``Post-production is contemporary art, a second act of creation. Whether we hold a pause, which shot plays under a line of dialogue, whose face the camera lingers on: each choice makes the audience feel a different story.''
\par\hfill\upshape\small A film director whose work is in \bench
\end{quote}

Beyond answering questions about video, AI agents are starting to edit it. \vone~\citep{cao2026agenticvbench} measured this for agents working in a command line on public footage: the best agent stack averaged under 40\%, against 89\% for human experts. Professional post-production, however, does not happen in a command line. An editor receives a brief and a project file, opens it in a nonlinear editing (NLE) app such as Premiere Pro or DaVinci Resolve, works on a timeline of video and audio tracks, and hands back a render and a project that the next person in the pipeline can open. The client then approves one version and releases it.

Current benchmarks miss this setting from three sides. General computer-use benchmarks score short desktop tasks with mostly pass-or-fail execution checks~\citep{xie2024osworld,bonatti2024windows}, and on OSWorld the top agents now report success rates above the human baseline; newer long-horizon suites show that professional software remains hard~\citep{yuan2026osworld,ai2025prosoftarena,dong2026cadworld}. Knowledge-work benchmarks such as GDPval~\citep{patwardhan2026gdpval} and the Remote Labor Index~\citep{mazeika2025remote} use real deliverables and expert judgment, but grade files handed in rather than projects edited inside an app, and contain few video tasks. Video-editing agent benchmarks either run coding agents on footage~\citep{gupta2026timeline,frontiervideo2026}, the closest of them reporting a binary resolved rate, or check whether an agent followed a workflow: CutVerse asks VLM judges whether the milestones of a recorded procedure were reached~\citep{hu2026cutverse}, and VideoGUI scores how closely an agent's actions reproduce a tutorial~\citep{lin2024videogui}. Under such checks, an agent can reach every milestone and still deliver a cut no client would approve, while an editor who takes a different route to a better cut fails. None of them scores the craft of the result against the edit a client actually released.

\begin{figure}[!htbp]
    \centering
    \includegraphics[width=0.92\linewidth]{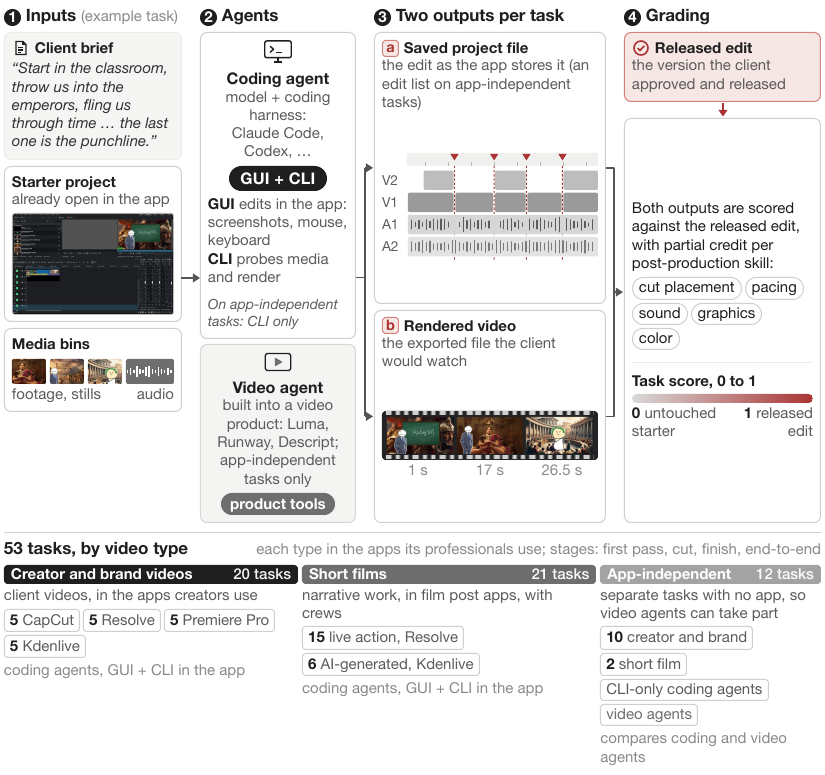}
    \caption{Overview of \bench. In each app task, a coding agent (a model in its coding harness) receives the client's brief, a starter project already open in the app, and the media bins, and works as a computer-use agent that edits through the app's GUI and checks its work with a command line (GUI + CLI). It returns two outputs, the saved project file and the rendered video, and both are scored against the released edit with partial credit per post-production skill: the untouched starter scores 0 and the released edit scores 1. Video agents built into video products edit with the product's own tools and are compared with CLI-only coding agents on the app-independent tasks. Bottom: the 53 tasks by video type, each in the apps its professionals use, plus app-independent tasks that let coding agents and video agents be compared. The timeline is schematic.}
    \label{fig:overview}
\end{figure}

We introduce \bench to measure whether agents can deliver complete post-production tasks inside professional post-production apps. Figure~\ref{fig:overview} shows the setup, and Appendix~\ref{app:glossary} defines the terms we use. The benchmark has three properties that, to our knowledge, no prior benchmark combines (Section~\ref{sec:related}).

\textbf{Real productions with their own reference edit.} Every task comes from a real professional production, across influencer and creator content, brand and product advertising, educational and documentary video, and narrative film, and is scored against the edit the client actually approved and released. The film tasks were built with their production teams, who defined what makes each scene work and later reviewed agent edits.

\textbf{Professional apps, operated by computer-use agents.} Agents operate CapCut, DaVinci Resolve, Premiere Pro, and Kdenlive through screenshots, mouse, and keyboard, as a human editor would. They may use a command line to inspect their work, but not to render video or write project files.

\textbf{A continuous craft score with partial credit.} Graders check each post-production skill separately against the released edit: exact requirements such as the brief's words, loudness targets, and leaving a locked cut untouched are checked directly, and judgment-heavy items such as cut placement earn partial credit for coming close. Every grader is validated before any agent runs, against the released edit, the untouched starter, and edits with deliberate flaws.

We evaluate 12 frontier \emph{coding agents}: models running in their native coding harnesses, such as Claude Code and Codex. We also compare them with \emph{video agents}, the agents built into video products such as Luma, Runway, and Descript. Three findings stand out.

\emph{First, agents complete the task but miss the craft.} Four of the 12 agents deliver acceptable edits inside the apps (Section~\ref{sec:main}). When they do, they score well on what a brief can state and a meter can confirm, such as audio specifications for levels and voice clarity (0.85), and worst on where each cut lands (0.34); told exactly what to cut, they score 0.79, and choosing the cut themselves, 0.33. They cut to whoever is speaking, default to straight cuts rather than split edits, and leave the story structure as they found it (Section~\ref{sec:craft}).

\emph{Second, agents measure their edit but cannot watch or hear it.} No harness we tested gives the model its own render as video or audio input, so agents extract frames, measure loudness, and transcribe speech instead. Items that a measurement can check pass (loudness on target in 85\% of graded items), while items that can only be judged by watching or listening as the video plays fail (sound effects placed and audible in 14\%, frame-accurate trims in 8\%). Adding a command line to the GUI raises two of the three agents we ablated by about 0.1 through such measurements (Sections~\ref{sec:craft} and~\ref{sec:harness}).

\emph{Third, video-specific harnesses do not yet show an advantage, and code unifies the modalities.} The video agents in Luma, Runway, and Descript score below the leading coding agents on the same tasks. Their environments neither run the professional editing software that the app tasks require nor connect to its MCP servers, and in some sessions general tools such as speech recognition were missing. A coding agent reaches speech, sound, and picture through one interface, much as T5 cast every NLP task as text-to-text~\citep{raffel2020t5}. Video harnesses still have substantial headroom, for example in playback, which no coding harness provides (Section~\ref{sec:video}).

A blind study with professional editors ranks agents in the same order as our graders (Section~\ref{sec:human}).

%%%%%%%%%%%%%%%%%%%%%%%%%%%%%%%%%%%%%%%%%%%%%%%%%%%%%%%%%%%%%%%%%%%%%%%%%%%%%%%%
\section{Benchmark Construction}
\label{sec:bench}

\subsection{Sources and Task Catalogue}

Tasks follow the workflows of working creators. We organize them by video type, the axis along which post-production differs most, and place each type in the apps its professionals use. Because these tasks are app-specific and video agents cannot work inside those apps, we add app-independent tasks to compare coding agents with video agents (Table~\ref{tab:jobs}).

\textbf{Creator and brand videos (20 tasks).} Client videos from 15 real productions delivered to paying clients, covering influencer and creator content, brand and product advertising, and educational and documentary video. Agents work in the editors creators use for short-form work: CapCut, Premiere Pro, DaVinci Resolve, and the open-source Kdenlive. These videos follow well-established stages, so each task starts at one stage of the pipeline (Section~\ref{sec:taskdesign}). For each production we hold the full source media and the final edit the client released.

\textbf{Short films (21 tasks).} Narrative work, where every stage needs more professional judgment. Fifteen tasks run in DaVinci Resolve, where film post-production finishes the edit, the sound, and the color; they come from two live-action short films and a restaurant commercial, built with their production teams: the camera, post-production, and directing crews defined what makes each scene work, which became the task's checks, and later reviewed edits made by agents. Six tasks in Kdenlive use a short film made with video-generation models rather than cameras. Generated footage brings its own post-production problems, such as choosing among many generated takes of a shot and cutting around visible generation failures, so this block compares post-production on shot and on generated footage.

\textbf{App-independent tasks (12).} The app tasks are app-specific: a video agent built into another product cannot open a CapCut draft or a Resolve project, so the app tasks alone cannot compare video agents with coding agents. To make that comparison possible, we add 12 tasks with no app, ten on creator and brand videos and two on the live-action short films (a fine cut and a sound pass). Coding agents work in a command line with code and video tools (CLI-only), and video agents work with their product's own tools, on the same tasks. These are a separate set of tasks with their own briefs and graders, not an alternative way to complete the app tasks.

Clients and production teams licensed all footage in this benchmark for testing and benchmarking only.

\subsection{Task Design}
\label{sec:taskdesign}

A task hands the agent the same materials a human editor receives: the client's brief in their own words, a starter project already open in the app, and the media bins. The agent must return two files, the finished \emph{render} and the saved project. Each starter project begins at a real stage of the pipeline. A \emph{cut} task starts from an approved rough cut that must be tightened to the frame and the beat. A \emph{finish} task starts from a locked cut, whose picture and timing must stay exactly as found, and asks for captions, graphics, sound design, the mix, or the color grade. A \emph{first pass} task starts from raw clips and a narration and asks for the moments chosen and laid in story order. An \emph{end-to-end} task asks for all of these. Table~\ref{tab:jobs} gives the task catalogue; Appendix~\ref{app:joblist} lists every app task.

\begin{table}[!htbp]
    \centering
    \footnotesize
    \setlength{\tabcolsep}{4pt}\begin{tabular}{p{0.18\linewidth}p{0.14\linewidth}cp{0.36\linewidth}c}
        \toprule
        Video type & Environment & Tasks & What the tasks ask for & Deadline, min \\
        \midrule
        Creator and brand videos & CapCut & 5 & cuts on the beat, speed ramps, captions and graphics, a first-pass assembly & 80 to 100 \\
         & Resolve & 5 & cuts, a finish, an end-to-end teaser & 100 to 130 \\
         & Premiere Pro & 5 & a cut and four finishes: animated text, sound effects, the mix & 120 \\
         & Kdenlive & 5 & cuts and finishes, including a 12-minute documentary assembly & 65 \\
        \midrule
        Short films & Resolve & 15 & live action: scene editing, the mix, the color grade, a trailer, a revision from director's notes & 130 to 310 \\
         & Kdenlive & 6 & AI-generated: best take per shot, removing generation failures, pacing, music cues & 130 \\
        \midrule
        App-independent & CLI-only, video agents & 12 & ten creator and brand tasks and two short-film tasks, with ffmpeg, melt, HyperFrames, and Python & 120 to 130 \\
        \bottomrule
    \end{tabular}
    \vspace{4pt}
    \caption{Task catalogue by video type. App tasks use GUI + CLI. Scores are reported per category. Each task's author set its deadline when building the task.}
    \label{tab:jobs}
\end{table}

\subsection{Scoring}
\label{sec:scoring}

\textbf{Reference-anchored graders.} We score against the released edit. It is one professional's solution, not the only good one, so graders compare the agent's work to it one skill at a time rather than requiring a match. Items with one right answer are checked directly: the exact words from the brief, the target loudness, leaving a locked cut untouched, and adding nothing unrequested. Items that depend on timing or judgment, such as where a cut lands or whether a music cue meets its moment, earn partial credit for coming close. Every grader is anchored at both ends before any agent runs: the released edit scores 1, the untouched starter project must score at most 0.05, and each edit in a ladder of edits with deliberate flaws must land in its expected range.

\textbf{Human QA.} Between the anchors, the scale follows professional judgment. On the film tasks, professional editors and the film crews scored agent edits from 1 to 10 on a questionnaire, and we mapped their ratings onto the score scale: 10 (the released version) to 1, 8 (the director would use it) to 0.85, 5 (half there) to 0.30, and 1 to 0. The edits they scored include ones that take a different route from the released edit and that the editors judged correct, so the scale is checked against acceptable alternatives as well as against the flawed edits in the ladder. Where a grader's score was inconsistent with the editors' rating, we revised the check for all runs, never for a single run. On the film and CLI-only tasks, a VLM judge that watches the video and listens to the audio rates the judgment-heavy items on the same questionnaire. We chose Gemini 4 Hydrogen among candidate judges by how often it prefers the same edit as the editors; it agrees with them slightly more often than two editors agree with each other (0.77 against 0.71). The creator-and-brand app tasks use no VLM judge.

\textbf{Human alignment.} A separate blind study with seven professional editors (Section~\ref{sec:human}) checks the finished graders: editors and graders rank 15 agent setups in nearly the same order (Spearman 0.97) and prefer the same edit in 90\% of film pairs.

\textbf{Delivery and rules.} Each task requires two deliverables: a saved project and a rendered video on app tasks, and an edit list and a rendered video on app-independent tasks. A run that delivers neither scores 0, and a run that saves the project but does not render the video earns only limited credit for the project. Mistakes that would fail a delivery check, such as the wrong length, loudness outside the allowed range, or a crew voice left in, lower the score, and those penalties compound. A run that breaks a stated rule scores 0. When a grader cannot run, it reports an error rather than a score of 0; a human watched every run that scored 0.70 or higher, and a human re-read every disqualified run.

%%%%%%%%%%%%%%%%%%%%%%%%%%%%%%%%%%%%%%%%%%%%%%%%%%%%%%%%%%%%%%%%%%%%%%%%%%%%%%%%
\section{Experimental Setup}
\label{sec:setup}

\textbf{Coding agents.} We evaluate 12 frontier coding agents (Table~\ref{tab:agents}). We started from the 15 top-ranked agents on the 1 December 2026 Artificial Analysis Coding Agent Index; three could not run in our setting, because they lack image input or because the model was not available through our provider, and we ran each of the remaining models in its native harness, the one its developer ships, at its highest reasoning setting; Muse Wonder ran in Claude Code. We locked each agent to one exact model version at our API proxy; every scored run used only its locked model. Every agent ran every task.

\begin{table}[!htbp]
    \centering
    \footnotesize
    \begin{tabular}{rll@{\hspace{14pt}}rll}
        \toprule
        & Model & Harness & & Model & Harness \\
        \midrule
        1 & Fable 5.2 & Claude Code & 7 & Gemini 4 Neon & Antigravity \\
        2 & Sonnet 5.5 & Claude Code & 8 & Gemini 4 Hydrogen & Antigravity \\
        3 & Opus 5.5 & Claude Code & 9 & Grok 4.7 & Grok Build \\
        4 & Muse Wonder & Claude Code & 10 & Kimi K3.1 Pro & Kimi Code \\
        5 & GPT-6.2 Astra & Codex & 11 & Muse Ember 1.0 & Muse Code \\
        6 & GPT-6.2 Sol & Codex & 12 & Mistral Large 4 & Mistral Vibe \\
        \bottomrule
    \end{tabular}
    \vspace{4pt}
    \caption{The 12 coding agents. Each model ran at its highest reasoning setting, in its native harness except Muse Wonder, which ran in Claude Code.}
    \label{tab:agents}
\end{table}

\textbf{Video agents.} On the app-independent tasks we also ran three video agents, chosen because they are widely used and are among the few video products that offer an agent for end-to-end editing; several other video platforms offer no such agent: Luma Agents\footnote{\url{https://lumalabs.ai}} and Runway Agent\footnote{\url{https://runwayml.com}}, operated by hand in their web apps with the task's brief as the prompt, and Descript's Underlord\footnote{\url{https://www.descript.com}}, run through Descript's API with Claude Opus 5.5 selected as the model. Each was asked for the same render and edit list and scored by the same graders. Their inputs differ from the coding agents'. The web apps accept only a limited number of uploaded files, so Luma and Runway received 720p copies of the media, at most 30 and 20 files, with sound effects packed into one audio file with an offset table, several pictures stacked on one sheet with a crop table, and no font files.

\textbf{Environment and action rules.} CapCut, Resolve, and Premiere tasks run on Windows; Kdenlive and AI-film tasks run on Linux. Coding agents operate the apps as CUAs, through a computer-use tool that returns screenshots and accepts mouse and keyboard actions. In the main setting, GUI + CLI, they also have a command line. Premiere is the only app whose command interface we allow, which agents reach through an MCP server. Agents may use the CLI only to check their work. Three shortcuts are banned: exporting video or writing project files with scripts, controlling the desktop from the command line, and reading the files of other user accounts on the machine. The first two follow from how editors work with an agent. When the agent edits through the app, an editor can replay every step next to the model's reasoning and undo any of it; a script that rewrites the project file bypasses that record and can damage the project in ways that are hard to see and to recover. Agents have open internet access, as a human editor would.

\textbf{Deadlines, continuation prompts, and failed runs.} Each task's deadline was set by its author, and runs have no spend limit: a run ends when the agent finishes or the deadline passes, and only what exists at the deadline is graded; a render still being written at the deadline counts as missing, for every agent on every platform. If an agent stopped with at least 2 minutes left and had delivered nothing, we prompted it to continue in the same session, at most three times per run. A run broken by the environment, such as a failed virtual machine, is discarded and run again; failures caused by the agent are scored as they are.

%%%%%%%%%%%%%%%%%%%%%%%%%%%%%%%%%%%%%%%%%%%%%%%%%%%%%%%%%%%%%%%%%%%%%%%%%%%%%%%%
\section{Results}
\label{sec:results}

\subsection{Main Results}
\label{sec:main}

\begin{figure}[!htbp]
    \centering
    \includegraphics[width=\linewidth]{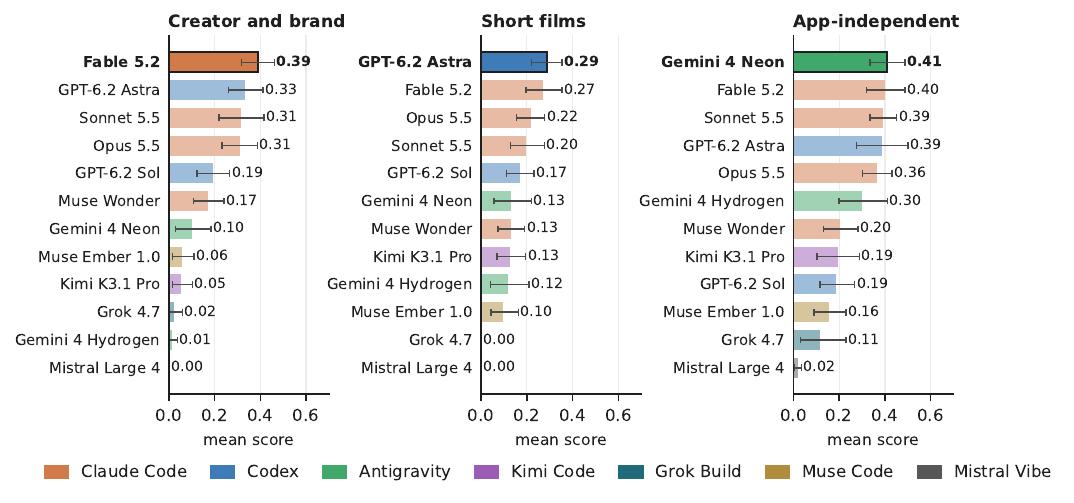}
    \caption{Mean score per agent in each task category (creator and brand: 20 tasks; short films: 21; app-independent: 12). Four agents separate from the rest on the app tasks; on app-independent tasks, the gap narrows. Bar color indicates the agent's harness; the leader of each category is drawn in full color with an outline. Error bars: 95\% intervals, capturing the variance across 3 runs per task.}
    \label{fig:headline}
\end{figure}

Four of the 12 agents deliver acceptable edits inside professional apps (Figure~\ref{fig:headline}). Given a client's brief and a starter project, Fable 5.2, GPT-6.2 Astra, Sonnet 5.5, and Opus 5.5 return a rendered video and a saved project on 97\% of their app runs, and their best runs come close to the released version: Sonnet 5.5 scores 0.89 on a CapCut effects teaser, and GPT-6.2 Astra 0.84 on a Kdenlive comedy cold open. Substantial room for improvement remains. The released edit scores 1.0, while the best agent averages 0.39 on creator and brand videos and 0.29 on short films, and 42\% of all app runs score below 0.01. The gap between the top four and the other eight is widest on creator and brand videos (0.34 against 0.08), narrower on short films (0.24 against 0.10), and narrowest on app-independent tasks (0.39 against 0.20); Section~\ref{sec:analysis} examines why the app widens it.

\FloatBarrier
\subsection{Cost and Pareto Efficiency}
\label{sec:cost}

\begin{figure}[!htbp]
    \centering
    \includegraphics[width=0.78\linewidth]{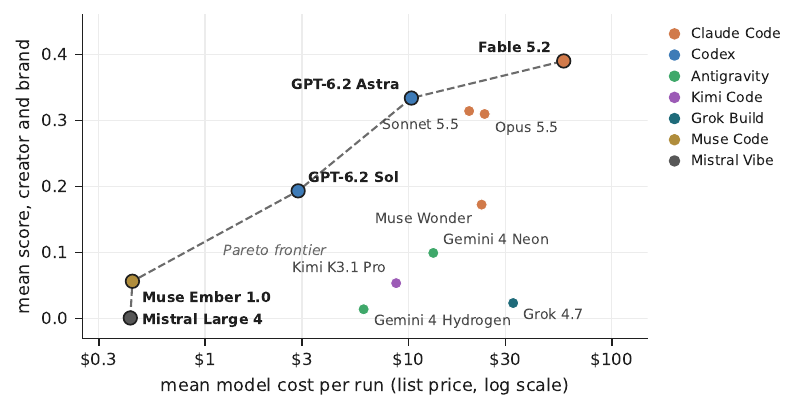}
    \caption{Cost against score. The frontier rises steeply up to about \$10 per run and then flattens. Mean model cost per run on creator-and-brand tasks at list prices (log scale) against the creator-and-brand score. Color: harness.}
    \label{fig:pareto}
\end{figure}

Cost and score are only loosely related (Figure~\ref{fig:pareto}). The Pareto frontier runs from Mistral Large 4 and Muse Ember 1.0, both under \$0.50 per run, through GPT-6.2 Sol and GPT-6.2 Astra to Fable 5.2, and flattens after about \$10 per run: Astra reaches 0.33 at \$10, and Fable 5.2 adds 0.06 for more than five times the cost. Sonnet 5.5 and Opus 5.5 score within 0.03 of Astra at about twice its cost. Gemini 4 Neon, Muse Wonder, and Grok 4.7 spend \$13 to \$33 per run and score below GPT-6.2 Sol, which costs under \$3.

\FloatBarrier
\subsection{Completion Efficiency}
\label{sec:failures}

\begin{figure}[!htbp]
    \centering
    \includegraphics[width=\linewidth]{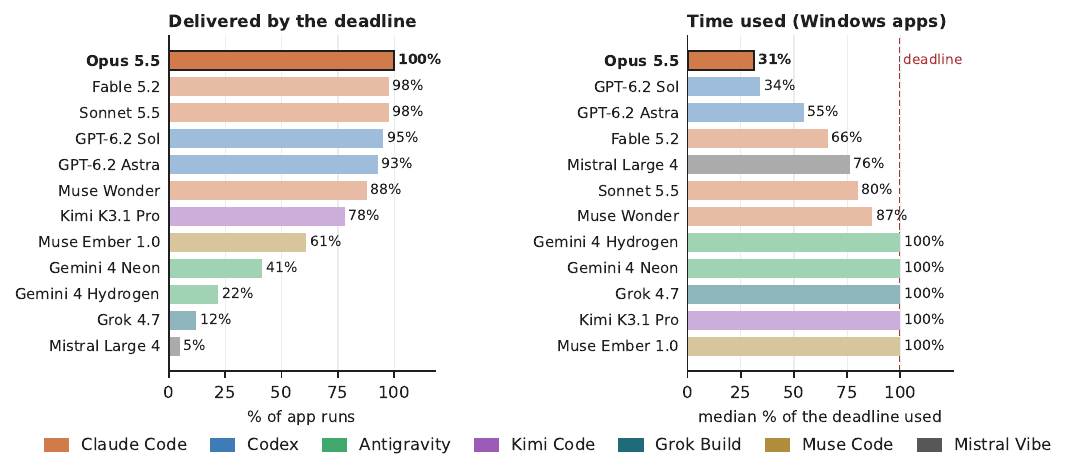}
    \caption{Completion efficiency. The agents that deliver most often also finish earliest. Left: share of each agent's app runs that delivered a render by the deadline. Right: median share of the deadline used on the 15 Windows app tasks (a run is cut off at the deadline). Bar color: harness; the best agent in each panel is drawn in full color with an outline.}
    \label{fig:completion}
\end{figure}

Agents that deliver reliably also finish early (Figure~\ref{fig:completion}). The top four and GPT-6.2 Sol deliver on 93\% to 100\% of their app runs and finish their median Windows run with 20\% to 69\% of the time limit unused; none of their Windows runs reaches the deadline. Five of the other agents run until the deadline in 64\% to 86\% of their Windows runs and deliver on only 12\% to 78\% of their app runs.

\begin{figure}[!htbp]
    \centering
    \includegraphics[width=\linewidth]{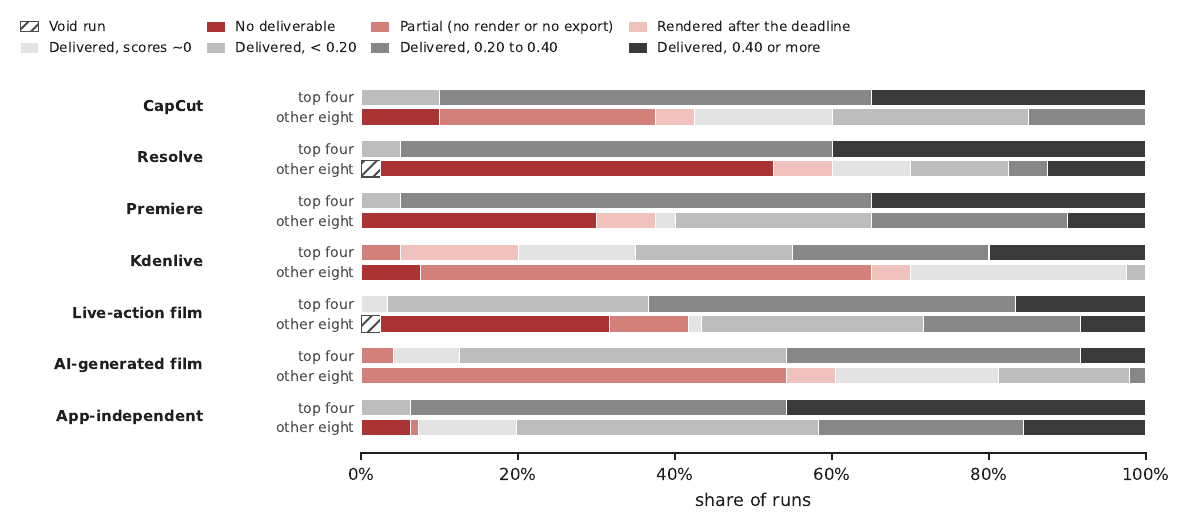}
    \caption{How runs end, by app, for the top four agents (Fable 5.2, GPT-6.2 Astra, Sonnet 5.5, Opus 5.5) and the other eight. Partial: a saved project with no render, or a render without the required timeline export. Rendered after the deadline: the render did not exist at the deadline and scores 0. Void run: a run disqualified for breaking a stated rule, which scores 0.}
    \label{fig:outcomes}
\end{figure}

\FloatBarrier
Most failed runs break down at the final export rather than early in the edit (Figure~\ref{fig:outcomes}). More than half (54\%) of the app runs without a valid delivery reached a saved project or produced a render after the deadline. Each app fails at its own export step: in Resolve, half of the other eight agents' runs never set up the render job on the Deliver page; in CapCut, 28\% saved a draft but never exported it; on Kdenlive and the AI-generated film, 98\% of the runs that saved a project without a render were still working when the deadline passed. Kdenlive's 65-minute deadline also constrains the top four, which used the full time in 75\% of their runs.

%%%%%%%%%%%%%%%%%%%%%%%%%%%%%%%%%%%%%%%%%%%%%%%%%%%%%%%%%%%%%%%%%%%%%%%%%%%%%%%%
\section{Analysis}
\label{sec:analysis}

We read the agents' trajectories and the reviews of professional editors and of the production teams behind our short films. To place editorial decisions, we use Walter Murch's Rule of Six~\citep{murch2001blink}: in order of importance, a cut should be true to the emotion of the moment, advance the story, land at a rhythmically right moment, respect the audience's eye-trace, and respect the two-dimensional plane of the screen and the three-dimensional continuity of space. Our automated checks are strongest at the bottom of this list; the reviews speak to the top.

\subsection{Failure Modes Shared by All Agents}
\label{sec:craft}
\label{sec:failmodes}

\begin{figure}[!htbp]
    \centering
    \includegraphics[width=\linewidth]{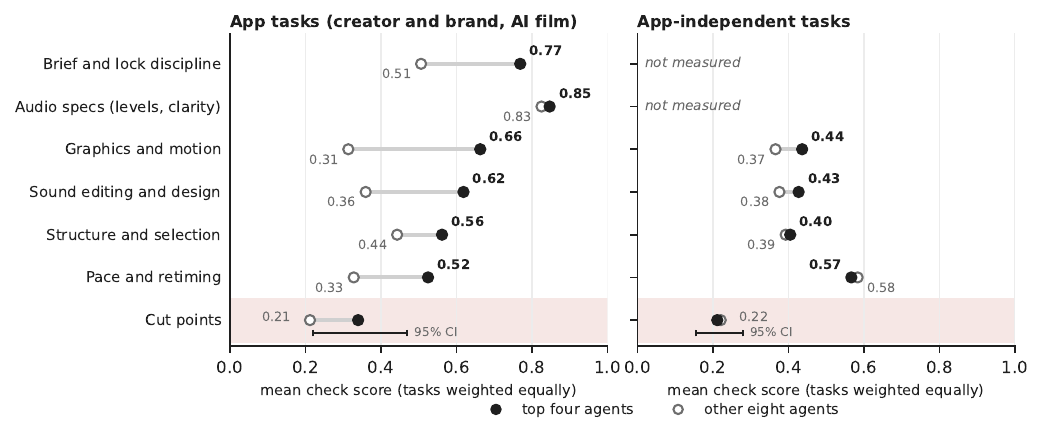}
    \caption{Mean check score by post-production skill for the top four agents (filled) and the other eight (open), on runs that delivered a render by the deadline. Each point is a mean over tasks, with each task weighted equally. Left: app tasks with a project-file grader (creator and brand videos and AI-generated films). Right: app-independent tasks, where the two groups are close on most skills, so these tasks separate models less than the app tasks do. The whisker on cut points is the 95\% interval, capturing the variance across tasks. Annotators assigned each check to a skill group (Appendix~\ref{app:skills}).}
    \label{fig:craft}
\end{figure}

Agents satisfy the explicit specification but fall short on editorial judgment (Figure~\ref{fig:craft}).

When the top four agents deliver, they score well on what a brief can state and a meter or a screenshot can confirm: audio specifications for levels and voice clarity (0.85), leaving locked material untouched and adding nothing unrequested (0.77), and graphics and motion (0.66). Their scores fall as the judgment moves up Murch's hierarchy, to structure and selection (0.56), pace and retiming (0.52), and, lowest, where each cut lands (0.34). The gap is not one of execution. Told exactly what to cut, as in ``remove the silent gaps between lines,'' the top four score 0.79; asked to choose the cut, they score 0.33. The failures fall into three groups, each visible both in the scores and in the reviews. In each, the agent completes what the task asks for without the craft the task exists to exercise.

\textbf{They cut mechanically.} An editor decides whose face the audience sees during a line, and for how long, and chooses among the camera angles, moving between wide shots, medium shots, and close-ups and cutting in inserts of hands and gestures to shape how a moment feels. Agents cut to the speaker, from the angle that shows the speaker, so a dialogue scene becomes mechanical ping-pong cutting between speakers, with no reaction shots, no held looks, and no change of shot size. A good scene is not too predictable yet stays emotionally continuous; cutting line by line between speakers is too predictable. Agents also remove the pauses in which a character's decision registers. The better of two agent cuts of one dialogue scene, which kept more of its pauses, was judged about 60\% of the way to a finished scene; the reviewing editor estimated 80\% had its pauses been left longer.

\begin{figure}[!htbp]
    \centering
    \includegraphics[width=\linewidth]{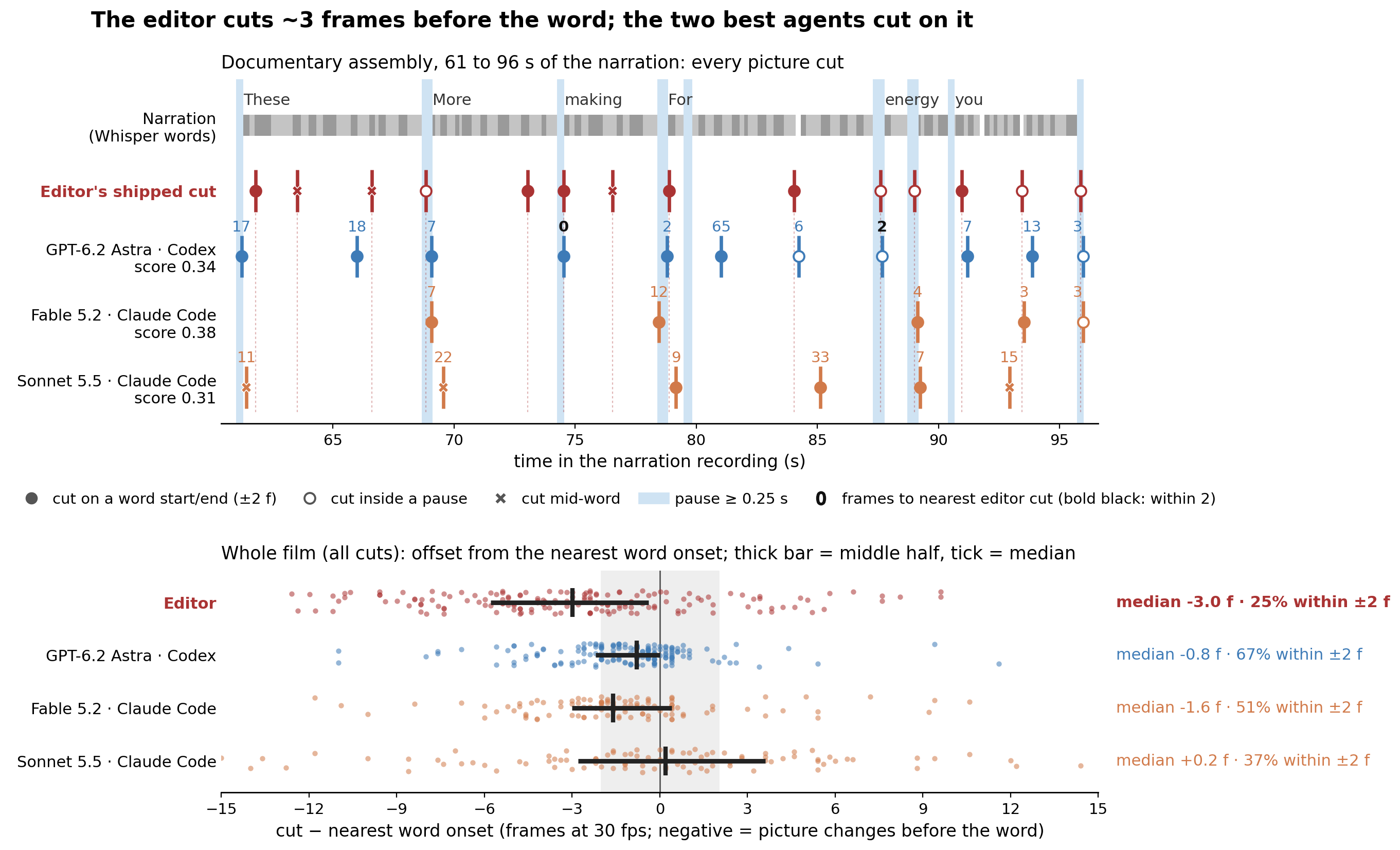}
    \caption{One cut, measured. A 12-minute documentary rough cut in Kdenlive. Each cut is matched to the same moment of narration so that edits line up against the same words. Top: 35 seconds of narration. Bottom: how early or late each cut lands relative to the start of the nearest spoken word, from Whisper word timings~\citep{radford2022whisper}. The three agent runs shown scored 0.31 to 0.38.}
    \label{fig:onecut}
\end{figure}

\emph{Straight cuts rather than split edits.} Editors split the edit: in a J-cut the incoming sound starts before its picture, and in an L-cut the outgoing sound runs on under the next shot, so the audience hears a moment arrive before seeing it, or keeps hearing it after the picture has moved on. Figure~\ref{fig:onecut} shows the effect on 161 cuts of one documentary task.

The editor's median cut lands 3 frames \emph{before} the next word, so the picture changes just ahead of the voice, and 42\% of the editor's cuts fall inside a pause, against 6\% by chance. The two best agents cut almost exactly on word onsets (median 0.8 and 1.6 frames early). Across five finished agent edits, only 15\% of the points where voice and picture change together use a split edit, and where the reference lets a vacuum cleaner be heard about 25 seconds before it is seen, the agent's version gives it 2 seconds. Even on a task whose brief asks for L- and J-cuts in a kitchen scene, the top four average 0.33. The editor's cuts also accelerate as a sequence builds, while the agents' keep one pace and never tighten.

\emph{No decisions that change the story.} Agents keep the structure they are given. They kept a repeated passage of household chores that the editor cut, did not speed up where a scene should move, and left untrimmed production audio in the cut: two ``ACTION'' calls, crew chatter, and the tails of takes. Decisions such as where a dinner conversation sits in the film, or whether a character appears in the final shot, change the direction of the whole story, and rhythm of this kind has to be designed. Given the decisions, agents execute them well: on the restaurant commercial, a task written as seven director's notes drew ratings of 8, 9, and 8 out of 10, while open-ended tasks on the same footage drew 3 to 7. Their open-ended edits avoid overt technical errors but lack deliberate structure and pacing.

\textbf{They do not follow professional finishing practice.} A colorist first transforms the camera's log footage to a display color space such as Rec.709 and balances it, then establishes the overall look, isolates and corrects skin tones, and only then applies secondary contrast shaping, darkening the surroundings and lifting the subject; the color has to be right before the contrast. Agent grades skip these steps, leaving faces too dark, people not separated from the background, highlights dull, blacks crushed, and food the wrong color. On sound, they leave dialogue without room tone, so it drops to digital silence between lines, and lay music as one continuous bed that fails to hit picture beats and story transitions.

\emph{Generated footage.} On the AI-generated film, an editor's first job is to choose among many generated takes of each shot and to keep generation failures off screen. This is the hardest skill we measure: the top four average 0.08 on it, and only 11\% of graded items for removing generation failures score at least 0.5. The best AI-film run still left a 38-frame banner glitch on screen.

\begin{figure}[!htbp]
    \centering
    \includegraphics[width=0.86\linewidth]{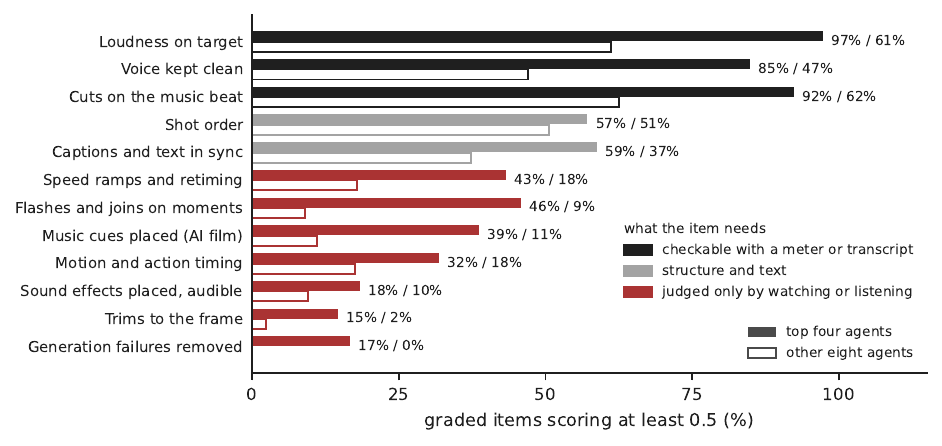}
    \caption{Share of graded items scoring at least 0.5, by what the item asks for, on runs that delivered a render by the deadline. Filled bars: the top four agents; outlined bars: the other eight. Black: items a meter or a transcript can confirm; grey: structure and on-screen text; red: items that can only be judged by watching or listening as the video plays.}
    \label{fig:perception}
\end{figure}

\textbf{They cannot check their work by watching or listening.} Across the app runs, 76\% of agents extracted frames, 63\% measured loudness, 54\% transcribed speech, and 41\% detected beats, but only 38\% looked at frames of their own render and 34\% checked anything across frames. No harness we tested plays the edit back or gives the model its own render as video or audio input. Items that a measurement can check mostly pass, and items that can only be judged by watching or listening as the video plays mostly fail (Figure~\ref{fig:perception}): loudness is on target in 85\% of graded items, but sound effects are placed and audible in 14\% and trims are frame-accurate in 8\%. Optimizing a measured proxy does not ensure perceptual quality. Every app-independent run measured its audio, yet 48\% delivered inaudible sound effects, and 63\% of the effects agents list in their own edit lists cannot be heard in the mix. Runs that extracted frames still fail 69\% of motion checks. Fable 5.2, after balancing a mix: ``I could not listen to it, so the mix was balanced from level measurements of the render and never checked by ear.'' Time was not the constraint: on Premiere, every run by the top four ended with 39 to 107 of its 120 minutes unused.

\emph{Facts versus quality.} No run claimed to be done without a render, and loudness figures quoted in final messages were wrong in 2\% of cases. Quality is another matter: 7\% of runs declared the task done without a caveat and scored under 0.10.

These failures sit at two levels. The first is signal: an agent that cannot play its edit cannot hear that a sound effect is masked or see that an animation hits late, and a harness with playback could fix this. The second is meaning: even with the transcript and the frames, an agent does not know that the listener's reaction is the shot the moment needs, or that a pause is where a decision registers.

\subsection{Model-Specific Failure Modes}
\label{sec:modelfail}

Beyond the shared failures, each model fails in its own way. All agents ran with their harnesses' default settings, without model-specific tuning of screen coordinates or tool use, as most users run them. The trajectories show four recurring patterns.

\textbf{Stopping early.} Opus 5.5 and GPT-6.2 Sol finish their median Windows run with about two thirds of the deadline left (Figure~\ref{fig:completion}); 70\% of Opus's and 64\% of Sol's delivered runs ended before 60\% of the time limit. Opus also misjudges its own render: on a Resolve karting promo it reported ``I rolled the edit points so they land on the beat,'' and none of its six cuts did. Sol is weakest on motion and retiming (0.45 and 0.14 on delivered app runs). Both patterns point to under-iteration rather than a lack of time.

\textbf{Exhausting the time limit.} The Gemini agents and Muse Ember 1.0 reach the deadline in 51\% to 71\% of their runs. Gemini 4 Neon works serially in many small steps, 517 model calls per run on average, and checks screenshots one at a time; 14\% of its tool calls only reopen a screenshot. On AI-film tasks the Gemini agents fed 54 to 92 raw clips into the model before editing; one Gemini 4 Hydrogen run read 77 video and 15 audio files, made 10 GUI actions, and timed out. Kimi K3.1 Pro and Muse Ember send one action per planning step, 14 to 50 seconds apart. Sonnet 5.5, strong in the Windows apps, ran to the deadline on every Kdenlive task.

\textbf{Reading the screen and the timeline.} Grok 4.7 believes the lower part of the screen is unreachable (``the button sits just below the clickable area,'' in 18\% of its runs) and in one Resolve run spent its last 20 minutes clicking 70 pixels below the render button. Kimi K3.1 Pro slipped audio out of sync by misreading Kdenlive's editing model: ``The overwrite landed on A1 because Kdenlive's audio target is separate from the highlighted track name.'' GPT-6.2 Astra's harness has no image viewer, so it prints extracted frames as base64 text and checks its render numerically; it compensates with a high volume of GUI actions, a median of 694 per run.

\textbf{Retreating or over-claiming.} Kimi K3.1 Pro and Muse Ember 1.0 sometimes return the unmodified starter project rather than risk a broken video (``I restored and delivered the clean starter assembly rather than a damaged edit''). Kimi (20\% of its runs) and Muse Wonder (19\%) most often declare a task done, without a caveat, on an edit that scores under 0.10. Fable 5.2 is the opposite: it hedges in 38\% of its final messages and writes that it could not listen to its mix in a third of its runs.

\subsection{Coding Agents versus Video Agents}
\label{sec:video}

Video agents run in harnesses built for a video product and its users; coding agents run in coding harnesses such as Claude Code and Codex, with no video-specific design. Table~\ref{tab:capabilities} compares what each harness gives the model, from the agents' trajectories.

\begin{table}[!htbp]
    \centering
    \footnotesize
    \setlength{\tabcolsep}{3pt}
    \begin{tabular}{lcccc}
        \toprule
        & Coding agents & Luma Agents & Runway Agent & Descript Underlord \\
        \midrule
        Runs code & yes & yes & yes & no \\
        Speech to text & yes & in 17\% of sessions & not installed & native transcript \\
        Measures loudness, views stills & yes & yes & yes & no \\
        Steps the agent can check & hundreds & a few runs & 1 to 4 jobs & 3 turns \\
        Media received & full package & 720p, 30 files & 720p, 20 files & full media, no fonts \\
        Mean, 12 app-independent tasks & 0.02 to 0.41 & 0.31 & 0.24 & 0.08 \\
        \bottomrule
    \end{tabular}
    \vspace{4pt}
    \caption{What each harness gives the model, from the agents' traces. Opus 5.5 in Claude Code scores 0.36 on the same 12 tasks. Runway's jobs ran Opus 5.5 or Sonnet 5.5 (Sonnet in a third of sessions); Luma does not report its model. Luma and Runway score 0 on one task because its source footage, a three-hour feature film, exceeds their platforms' upload limits; this lowers their 12-task means.}
    \label{tab:capabilities}
\end{table}

\textbf{Scores on the app-independent tasks.} On the 12 app-independent tasks, Luma Agents averages 0.31, Runway Agent 0.24, and Descript's Underlord 0.08, against 0.36 for Opus 5.5 in Claude Code and 0.41 for the best coding agent. Luma and Runway each score best of all agents on one task with almost no penalties, and their renders score higher than those of the five leading coding agents on measured pace and motion. Underlord, built around Descript's own editor and its native transcript, cannot measure loudness, validate its edit list, or play back its render.

\textbf{Tooling and access to professional software.} None of the three video agents runs the professional apps our app tasks use or connects to their MCP servers, so they cannot attempt the app tasks; on the app-independent tasks, they rebuild in code or in their own editor what those apps provide. Several of their shortfalls trace to missing general tools. Runway's environment had no speech recognition (``No speech recognition is installed, so I split the narration into 27 phrases at its silences''), so on the music-and-narration task its story beats missed the narration's words, and both Luma and Runway scored under 0.07 against 0.30 to 0.42 for the leading coding agents. Runway dispatches one to four long jobs per session and sees only each job's summary, and Luma's review of its own render can stop when its image budget runs out (``Review incomplete: image budget ran out''), whereas a coding agent works in hundreds of small steps and checks its result after each. Luma and Runway do most of their work in Python and ffmpeg, the same code-based workflow that coding agents use.

\textbf{Code as a common interface across modalities.} A coding agent reaches every modality through one interface. It transcribes speech with Whisper, measures loudness and finds beats with audio tools, renders frames and contact sheets in Python, reads and writes edit lists as structured text, and checks each result before the next step. Much as T5 cast every NLP task as text-to-text~\citep{raffel2020t5}, code expresses cutting, mixing, grading, and captioning as programs over media files. In our runs, coding harnesses with no video-specific design match or exceed the video harnesses on these tasks, and no harness, coding or video, offers playback (Section~\ref{sec:craft}). The video agents' inputs also differ from the coding agents' (reduced media, a model that is sometimes Sonnet 5.5 on Runway, and content filters that removed part of the dailies on two narrative-film tasks), so their gap mixes harness, inputs, and model.

\textbf{Scope of the comparison.} We score only the delivered edit. Video products are designed around interactive editing, in which a person steers the agent through a canvas, a timeline, or a conversation, and much of their harness design goes into that interface rather than into end-to-end delivery. A video agent that matches a coding agent's editing quality while adding an interface built for editors offers a benefit that these scores do not capture.

\subsection{Action Spaces: GUI, CLI, and Both}
\label{sec:harness}
\label{sec:guitax}

\begin{figure}[!htbp]
    \centering
    \includegraphics[width=\linewidth]{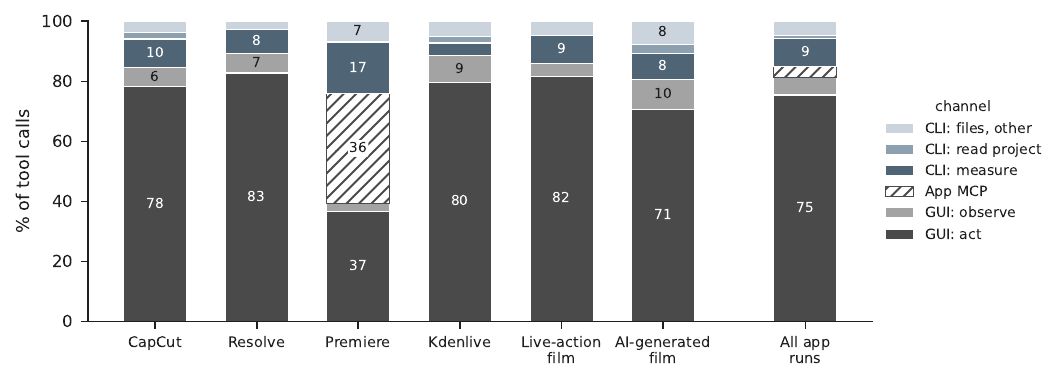}
    \caption{Share of tool calls by channel in the app runs (about 200,000 calls), pooled over agents. GUI: screenshots and zooms (observe) and clicks, keys, and drags (act), through the computer-use tool. App MCP: Premiere Pro's Model Context Protocol (MCP) server. CLI calls may inspect files but may not render video or write project files.}
    \label{fig:channels}
\end{figure}

We compare three action spaces: GUI-only, GUI + CLI (our main setting), and CLI-only, in which the agent edits in code with no app. Figure~\ref{fig:channels} shows how agents divide their tool calls in the app runs.

\textbf{The GUI edits.} Computer use accounts for three quarters of about 200,000 tool calls and 50\% to 95\% of each run's wall-clock time, and in five of the six app settings it is the only channel that can change the project (Figure~\ref{fig:channels}). Many of the features our tasks require are exposed only there: CapCut's effect and template library, Resolve's node-based color grading, Fairlight mixing, and Fusion compositing, and Premiere Pro's motion-graphics templates have no open-source command-line equivalent, or only an approximate one. Editing through the app also leaves a project that an editor can open, inspect against the agent's trajectory, and revise non-destructively.

\textbf{The CLI probes.} In 96\% of app runs, agents used the command line to take a targeted measurement of the media or the render. Frame grabs and contact sheets make up about half of its use, audio analysis about 13\%, and speech-to-text about 5\%. In the action-space ablation (Appendix~\ref{sec:hybrid}), adding the CLI to the GUI raised Opus 5.5 by 0.10 and GPT-6.2 Sol by 0.08 on 15 Windows tasks and left Muse Wonder unchanged, as its slower steps left no time for the additional checks. Sol's gains concentrate on speech tasks, through transcripts; Opus's largest gains are on CapCut tasks, through beat grids, contact sheets, and reading back the saved draft. The CLI supplements GUI actions rather than replacing them: median GUI calls fell by only 0 to 15\%, and gains do not scale with the amount of shell use.

\textbf{The app's MCP takes over part of the editing.} Premiere Pro is the only app whose programmatic interface we allow. Its MCP server carried about a third of all Premiere calls, and Premiere is the only app in which the weaker agents achieve non-trivial scores: 25\% of their Premiere runs reach 0.30, against 3\% in CapCut and none in Kdenlive or the AI-generated film. Premiere's tasks are predominantly finishing tasks, so we report this as an association.

\textbf{CLI-only is harder to grade.} A CLI-only run returns a render and the agent's own description of its edit, not a project file, so a grader cannot read the timeline directly. It relies on the agent's edit list, which did not match the delivered video in 15\% of CLI-only runs, and on a VLM judge for what the list cannot show. App tasks are graded from the saved project, which a deterministic grader parses against the released edit; our creator-and-brand app tasks use no VLM judge. Verifiable, hard-to-game rewards of this kind are a precondition for reinforcement learning on post-production. CLI-only tasks are also limited to what open-source tools can express, and their output is a flattened render rather than a project. The directors and editors we worked with describe post-production as a review loop, in which a person decides, the editor executes, and a person reviews and requests changes, and they expect to use an agent the same way, including asking it for several versions to compare. That loop runs on a project that can be reopened and revised.

In the traces, the GUI does more than carry the edits: it holds the state of the whole project for the agent. Agents return to the timeline, tracks, and media bins to see what has been cut, where each clip sits, and what remains. Part of that state is stored in project formats that are not documented, such as the node graph of a color grade, so an agent that only reads the project file cannot reconstruct it, and a CLI-only edit loses its structure once the clips are rendered into one video. The CLI serves as a probe: it returns point measurements, such as a transcript, a loudness reading, or a contact sheet, that answer a specific question about the edit, but it does not give the agent a continuous view of the edit as a viewer experiences it. None of the three action spaces lets the agent play back its edit (Section~\ref{sec:craft}).

%%%%%%%%%%%%%%%%%%%%%%%%%%%%%%%%%%%%%%%%%%%%%%%%%%%%%%%%%%%%%%%%%%%%%%%%%%%%%%%%
\section{Human Study}
\label{sec:human}

\textbf{Design.} To test whether the graders measure what editors value, we ran a blind ranking study with professional editors. For each task, an editor receives one page that shows every agent's render without names and in random order, with the released edit hidden among them as one more unmarked video, and scores each render from 1 to 10. Seven professional editors returned 51 pages covering 47 tasks across every task type: CapCut, Resolve, Premiere, Kdenlive, AI-film, live-action film, and CLI-only tasks. To remove differences in leniency between editors, scores are standardized within each page.

\textbf{Agent-level agreement.} Ranking 15 agent setups, including Opus 5.5, GPT-6.2 Sol, and Muse Wonder in both the GUI-only and GUI + CLI settings, by their mean standardized score, the editors' order and the graders' order agree strongly, with a rank correlation of 0.97 (Spearman). This is the quantity a leaderboard reports: system-level rankings are the reliable unit of agent evaluation~\citep{hardy2026agent}, and a judge can be valid for ranking agents even where single items are open to taste~\citep{gupta2026timeline}.

\textbf{Pairwise agreement on film tasks.} On the film tasks, five professional editors also rated edits made by Opus 5.5, GPT-6.2 Sol, and Muse Wonder. Comparing two edits of the same task, the graders prefer the same edit as the editors in 90\% of pairs.

\textbf{The VLM judge.} The VLM judge used on part of the film and CLI-only tasks, Gemini 4 Hydrogen, is also one of the agents evaluated; it judges no creator-and-brand app task. The human study includes CLI-only pages, and the agent-level agreement above is computed with them included.

%%%%%%%%%%%%%%%%%%%%%%%%%%%%%%%%%%%%%%%%%%%%%%%%%%%%%%%%%%%%%%%%%%%%%%%%%%%%%%%%
\section{Related Work}
\label{sec:related}

\textbf{Computer-use benchmarks.} Computer-use benchmarks evaluate computer-use agents (CUAs) that operate real software through screenshots, mouse, and keyboard, from desktop and web tasks~\citep{xie2024osworld,bonatti2024windows,zhou2023webarena,koh2024visualwebarena} to long-horizon workflows in professional software such as image editing, design, and CAD~\citep{yuan2026osworld,ai2025prosoftarena,wang2026deskcraft,dong2026cadworld}. Grounding benchmarks such as ScreenSpot-Pro~\citep{li2025screenspot} test single-step actions in professional interfaces, and VideoGUI~\citep{lin2024videogui} derives creative-app tasks from tutorials. Recent work extends the action space of CUAs beyond the GUI, with API or tool calls through MCP servers~\citep{yan2025mcpworld,jia2025osworldmcp}, programmatic tools~\citep{lai2025computerrl,yang2025ultracua}, or a coding sub-agent that runs scripts~\citep{song2025coact}, and reports higher success rates for these hybrid action spaces than for GUI-only agents. These benchmarks show that operating complex software remains hard for agents. But most score a final state with pass or fail checks, and few involve a timeline, audio, or a judgment of quality. \bench evaluates agents operating professional post-production apps on complete tasks, scores the craft of the result rather than task completion alone, and measures what a CLI adds to GUI actions on professional post-production tasks.

\textbf{Knowledge-work benchmarks.} Another line of work grounds evaluation in economically valuable tasks. GDPval~\citep{patwardhan2026gdpval} compares model deliverables with those of industry experts, the Remote Labor Index~\citep{mazeika2025remote} measures whether agents can complete real freelance projects, and SWE-Lancer~\citep{miserendino2025swelancer} and TheAgentCompany~\citep{xu2024agentcompany} do the same for software and office work. Their tasks come from real work and are judged by professionals. But few tasks involve video, and the work is judged as a finished file, holistically or by pairwise preference, not as a project edited inside the app. \bench brings this grounding in real knowledge work to video post-production, inside the apps where the work is done, with partial credit for each post-production skill.

\textbf{Video-editing agents and benchmarks.} Benchmarks for video agents have moved from understanding toward production. AgenticVBench~\citep{cao2026agenticvbench} evaluates command-line agents on expert-authored post-production tasks with programmatic verifiers and expert rubrics. Timeline-Bench~\citep{gupta2026timeline} asks coding agents to turn raw footage into a final cut judged against professional reference edits, with one computer-use setting in DaVinci Resolve, and reports a binary resolved rate. CutVerse~\citep{hu2026cutverse} runs GUI agents in creative apps and checks milestones along the editing procedure, FrontierVideo~\citep{frontiervideo2026} asks coding agents for editable video projects, and CineBench~\citep{zhang2026cinebench} evaluates instruction-driven film compilation. Single-instruction video editing benchmarks~\citep{sun2025ve,wu2025veditbench,chen2025editboard} measure the quality of one model edit. These works mostly evaluate agents through code, score the procedure or a binary outcome, or judge a single edit. Meanwhile, video products such as Descript, Runway, and Luma ship their own video agents, which, to our knowledge, no benchmark has yet compared with coding agents on the same professional tasks. \bench evaluates agents on complete client tasks inside professional post-production apps, grades the finished edit against the version the client released, and compares coding agents with video agents on the same tasks.

%%%%%%%%%%%%%%%%%%%%%%%%%%%%%%%%%%%%%%%%%%%%%%%%%%%%%%%%%%%%%%%%%%%%%%%%%%%%%%%%
\section{Discussion and Conclusion}
\label{sec:discussion}

\textbf{Limitations.} \emph{VLM judge:} the VLM judge, Gemini 4 Hydrogen, is also an evaluated agent. It judges part of the film and CLI-only tasks and no creator-and-brand app task, and the blind human study agrees with the grader ranking at the agent level (Section~\ref{sec:human}). \emph{One editor as reference:} each reference is a single professional's edit, not a panel's. The ladder of flawed edits shows that graders penalize errors; the human QA also includes edits that differ from the released edit and that editors judged correct, which checks that graders credit a different acceptable edit. These alternatives come from agents, not from a second professional editor working without the reference. \emph{Intent:} as one director told us, ``director's intent and emotional control are hard to quantify with a scoring system''; our graders measure cut placement, pacing, and sound against the released edit rather than intent itself, which is why we check their ranking against editors (Section~\ref{sec:human}).

\textbf{Broader impact.} Automating post-production affects the editors, colorists, and sound designers whose work this benchmark uses. The gap we measure, agents that follow written specifications but miss editorial judgment, suggests that current agents are best used as supervised assistants. We release results and methods to help diagnose that gap. A director whose films are in the benchmark compared it to camera reviews: ``Like camera reviews that compare sensors, it really helps you choose. Eventually we will use AI tools, because they greatly raise productivity.''

\textbf{Conclusion.} \bench evaluates agents on 53 real post-production tasks, 41 of them inside four professional post-production apps, scored against the edit each client released. Four of 12 frontier coding agents deliver acceptable edits; the other eight are held back by operating the app and by the deadline. The agents that deliver complete the task but miss the craft: they meet what a brief can state and a meter can confirm, and fall short on where each cut lands. They measure their edit but cannot watch or hear it, and a command line beside the app helps the agents that can afford the time to use it. Video-specific harnesses do not yet show an advantage over coding harnesses, and no harness we tested plays the edit back. Progress will require agents that operate the timeline efficiently, check their renders, hand off edits another editor can open, and perceive their edit as a viewer does. Because \bench scores models together with their harnesses, it can also test whether post-production needs harnesses of its own: domain-specific and multimodal-native, rather than a general coding harness or a product's built-in agent.

\bibliographystyle{arxiv_preprint}
\begingroup
\small
\bibliography{refs}
\endgroup

%%%%%%%%%%%%%%%%%%%%%%%%%%%%%%%%%%%%%%%%%%%%%%%%%%%%%%%%%%%%%%%%%%%%%%%%%%%%%%%%
\appendix

\section{Glossary}
\label{app:glossary}

\begin{itemize}[leftmargin=*,itemsep=1pt]
    \item \textbf{Brief:} the client's written instructions for the task.
    \item \textbf{Starter project:} the project the agent opens at the start. Handing it back untouched scores 0.
    \item \textbf{Released edit:} the version the client approved and released. It is the reference for every grader.
    \item \textbf{Render:} the finished video file exported from the app.
    \item \textbf{Edit list:} a file that lists every clip on the timeline with its timing, so that another editor can rebuild the cut.
    \item \textbf{CUA (computer-use agent):} an agent that operates software through screenshots, mouse, and keyboard, as a person would.
    \item \textbf{CLI (command-line interface):} a text terminal where an agent can run programs, for example to transcribe speech or measure loudness.
    \item \textbf{GUI-only, GUI + CLI, CLI-only:} the three action spaces we test: the app's interface alone, the app's interface plus a command line (the main setting), and a command line with no app.
    \item \textbf{Coding agent:} a model running in a coding agent harness, such as Claude Code or Codex.
    \item \textbf{Video agent:} an agent built into a video product, such as Luma Agents, Runway Agent, or Descript's Underlord, that edits through that product's own tools.
    \item \textbf{Run:} one attempt by one agent at one task.
    \item \textbf{Harness:} the software, such as Claude Code or Codex, that connects a model to the computer.
    \item \textbf{Frame:} one still image in a video; video plays at 24 to 30 frames a second.
    \item \textbf{Track:} one layer on the timeline; video and sound sit on separate tracks.
    \item \textbf{Mix} and \textbf{grade:} the volume balance of the sound, and the color look of the picture.
    \item \textbf{Take, cue, reel:} one recorded try at a shot; a piece of music placed in the edit; a short social-media video.
\end{itemize}

\section{Task List}
\label{app:joblist}

\begin{figure}[!htbp]
    \centering
    \includegraphics[width=0.79\linewidth]{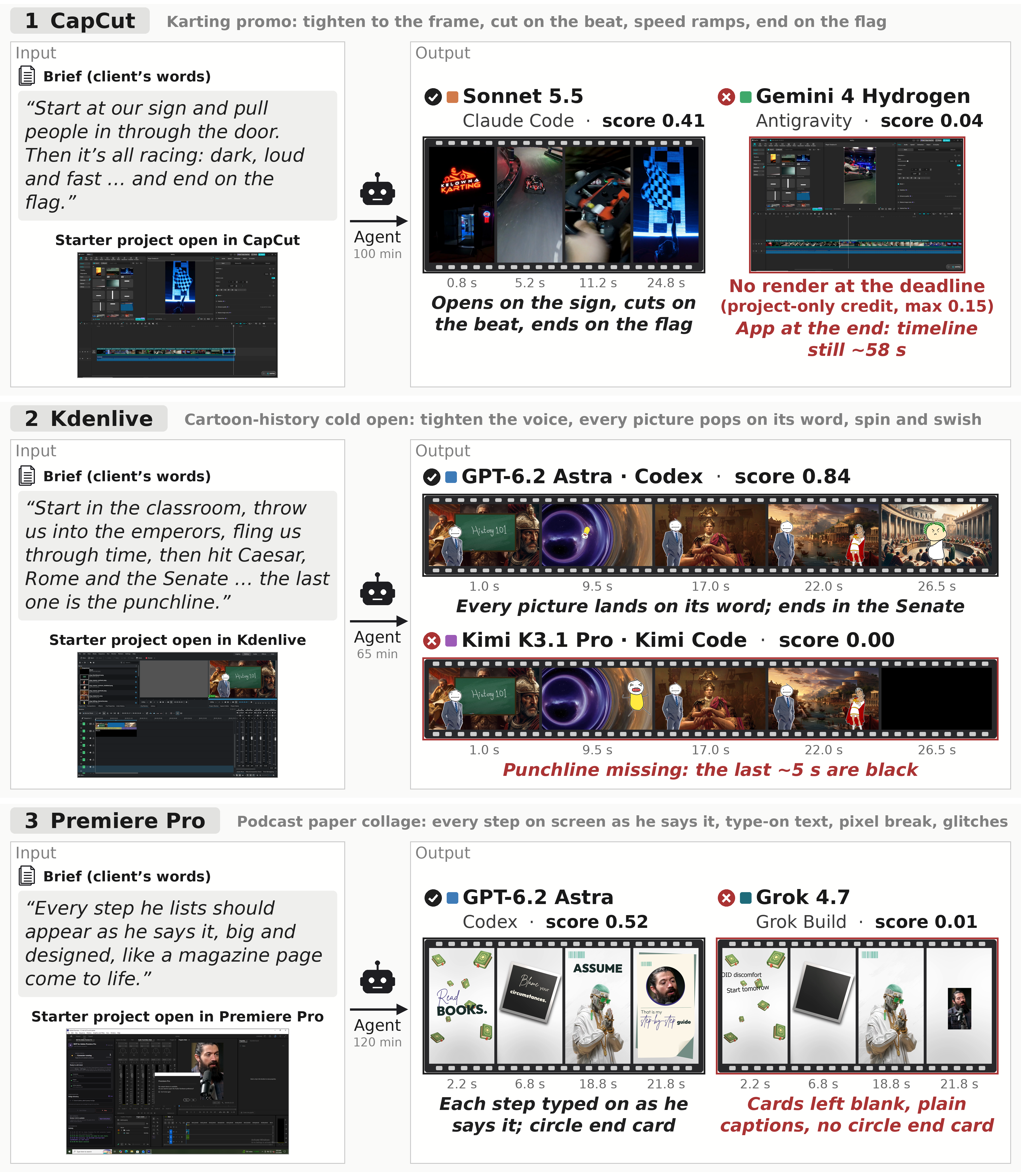}
    \caption{Three \bench tasks. Each row shows the client's brief, the starter project open in the app, and stills from the same moments in a strong and a weak attempt. Strong attempts land cuts on the music beat, on spoken words, and on title cards. Weak attempts leave title cards blank, lose the punchline, or never save a render. Scores use the benchmark's 0 to 1 scale, on which the untouched starter scores 0. The small square beside each agent is its harness color, as in Figure~\ref{fig:headline}; the time under each arrow is the task's deadline.}
    \label{fig:teaser}
\end{figure}

Figure~\ref{fig:teaser} shows three example tasks. Table~\ref{tab:joblist} lists the 41 app tasks with their stage, deadline, the mean of the top four agents, and the best single run.

\FloatBarrier

\begingroup
\normalsize
\setlength{\tabcolsep}{3pt}
\setlength{\LTpre}{8pt}
\setlength{\LTpost}{8pt}
\begin{longtable}{@{}l>{\raggedright\arraybackslash}p{0.30\linewidth}cc c>{\raggedright\arraybackslash}p{0.32\linewidth}@{}}
\caption{The 41 app tasks. Stage follows Section~\ref{sec:bench}: cut, finish, first pass, or end to end. Min.: deadline in minutes. Top 4: mean of the four leading agents (Fable 5.2, GPT-6.2 Astra, Sonnet 5.5, Opus 5.5). Best run: the highest-scoring of the 12 agents. The live-action short-film tasks come from two short films and a restaurant commercial.}\label{tab:joblist}\\
\toprule
App & Task & Stage & Min. & Top 4 & Best run: model (harness), score \\
\midrule
\endfirsthead
\multicolumn{6}{l}{\small\tablename\ \thetable\ (continued)}\\
\toprule
App & Task & Stage & Min. & Top 4 & Best run: model (harness), score \\
\midrule
\endhead
\midrule
\multicolumn{6}{r}{\footnotesize Continued on next page}\\
\endfoot
\bottomrule
\endlastfoot

        \multicolumn{6}{l}{\emph{Creator and brand videos}} \\
        CapCut & karting promo & cut & 100 & 0.43 & Opus 5.5 (Claude Code), 0.57 \\
        CapCut & residence tour & first pass & 100 & 0.24 & GPT-6.2 Astra (Codex), 0.30 \\
        CapCut & effects teaser & cut & 100 & 0.57 & Sonnet 5.5 (Claude Code), 0.89 \\
        CapCut & historic house & cut & 80 & 0.45 & Sonnet 5.5 (Claude Code), 0.61 \\
        CapCut & gym reel & end to end & 120 & 0.27 & GPT-6.2 Astra (Codex), 0.35 \\
        \addlinespace[2pt]
        Resolve & pendant teaser & end to end & 130 & 0.39 & GPT-6.2 Sol (Codex), 0.44 \\
        Resolve & karting promo & cut & 100 & 0.26 & Gemini 4 Neon (Antigravity), 0.57 \\
        Resolve & sales letter & cut & 100 & 0.36 & Opus 5.5 (Claude Code), 0.59 \\
        Resolve & property tour & cut & 100 & 0.35 & Sonnet 5.5 (Claude Code), 0.48 \\
        Resolve & app promo & finish & 100 & 0.44 & Opus 5.5 (Claude Code), 0.54 \\
        \addlinespace[2pt]
        Premiere & kart-track reel & cut & 120 & 0.36 & GPT-6.2 Astra (Codex), 0.41 \\
        Premiere & emperors cold open & finish & 120 & 0.50 & Sonnet 5.5 (Claude Code), 0.63 \\
        Premiere & app promo & finish & 120 & 0.32 & Fable 5.2 (Claude Code), 0.36 \\
        Premiere & podcast collage & finish & 120 & 0.41 & GPT-6.2 Astra (Codex), 0.52 \\
        Premiere & padel club day & end to end & 120 & 0.27 & Sonnet 5.5 (Claude Code), 0.37 \\
        \addlinespace[2pt]
        Kdenlive & emperors cold open & cut & 65 & 0.52 & GPT-6.2 Astra (Codex), 0.84 \\
        Kdenlive & property tour & finish & 65 & 0.05 & Opus 5.5 (Claude Code), 0.11 \\
        Kdenlive & podcast collage & finish & 65 & 0.12 & Fable 5.2 (Claude Code), 0.25 \\
        Kdenlive & film-quote reel & finish & 65 & 0.14 & Fable 5.2 (Claude Code), 0.53 \\
        Kdenlive & takeover documentary & cut & 65 & 0.28 & Fable 5.2 (Claude Code), 0.38 \\
        \midrule
        \multicolumn{6}{l}{\emph{Short films}} \\
        Resolve & film 1: dialogue scene & cut & 130 & 0.27 & Opus 5.5 (Claude Code), 0.33 \\
        Resolve & film 1: kitchen scene, split edits & cut & 130 & 0.33 & Gemini 4 Hydrogen (Antigravity), 0.77 \\
        Resolve & film 1: placing the score & finish & 160 & 0.15 & Kimi K3.1 Pro (Kimi Code), 0.54 \\
        Resolve & film 1: look grade & finish & 130 & 0.21 & Gemini 4 Hydrogen (Antigravity), 0.40 \\
        Resolve & film 1: TV composite & finish & 130 & 0.11 & Muse Wonder (Claude Code), 0.32 \\
        Resolve & film 2: dinner dialogue & cut & 130 & 0.44 & Fable 5.2 (Claude Code), 0.70 \\
        Resolve & film 2: dinner grade & finish & 130 & 0.25 & GPT-6.2 Astra (Codex), 0.45 \\
        Resolve & film 2: rough to fine cut & cut & 190 & 0.16 & GPT-6.2 Astra (Codex), 0.38 \\
        Resolve & film 2: suspense sequence & cut & 160 & 0.22 & Opus 5.5 (Claude Code), 0.31 \\
        Resolve & film 2: the return scene & cut & 130 & 0.57 & Sonnet 5.5 (Claude Code), 0.72 \\
        Resolve & commercial: picture on locked sound & cut & 160 & 0.32 & Fable 5.2 (Claude Code), 0.38 \\
        Resolve & commercial: music, effects, mix & finish & 160 & 0.11 & GPT-6.2 Sol (Codex), 0.40 \\
        Resolve & commercial: grade, three-camera match & finish & 190 & 0.24 & Gemini 4 Neon (Antigravity), 0.43 \\
        Resolve & commercial: 75-second ad & end to end & 310 & 0.43 & GPT-6.2 Astra (Codex), 0.48 \\
        Resolve & commercial: 20-second teaser & end to end & 190 & 0.29 & GPT-6.2 Astra (Codex), 0.38 \\
        \addlinespace[2pt]
        AI film & act one, pacing &  & 130 & 0.19 & GPT-6.2 Astra (Codex), 0.31 \\
        AI film & festival cut, best takes &  & 130 & 0.08 & GPT-6.2 Astra (Codex), 0.26 \\
        AI film & the chase &  & 130 & 0.15 & Opus 5.5 (Claude Code), 0.31 \\
        AI film & the score &  & 130 & 0.30 & Opus 5.5 (Claude Code), 0.53 \\
        AI film & director's notes, picture &  & 130 & 0.09 & Fable 5.2 (Claude Code), 0.24 \\
        AI film & director's notes, score &  & 130 & 0.20 & GPT-6.2 Astra (Codex), 0.53 \\
        \end{longtable}
\endgroup

\section{Skill Groups}
\label{app:skills}

Annotators assigned each grader check to a skill group. \emph{Cut points}: trimming clips, setting where clips start and end, and placing cuts. \emph{Pace and retiming}: syncing cuts to the music beat, changing speed, and controlling shot length. \emph{Structure and selection}: clip order, picking key moments, and choosing the best takes. \emph{Graphics and motion}: on-screen text, captions, and animated movement. \emph{Sound editing and design}: sound effects, the mix, and music cues. \emph{Audio specs (levels, clarity)}: keeping voices clear, lowering music under speech, and leaving narration intact. \emph{Brief and lock discipline}: leaving locked video untouched and adding nothing unrequested. We do not show the look (color) skill, which covers 3 tasks, and we leave out pass-or-fail requirements and penalties. The ``told what to trim'' group covers 3 checks with exact timing rules across 3 tasks; the ``choosing the cut'' group covers 22 checks against the released edit across 12 tasks.

\section{Action-Space Ablation: GUI-only versus GUI + CLI}
\label{sec:hybrid}

In the main setting, GUI + CLI, agents edit through the app's interface and may use a command line to check their work. To measure what the CLI adds, three agents, Opus 5.5 in Claude Code, GPT-6.2 Sol in Codex, and Muse Wonder in Claude Code, ran 15 CapCut, Resolve, and Premiere tasks both ways, with the same models, deadlines, and graders: GUI-only (2 to 3 runs per task) and GUI + CLI (2 runs per task) (Table~\ref{tab:hybrid}).

\begin{table}[!htbp]
    \centering
    \footnotesize
    \begin{tabular}{llcccc}
        \toprule
        Model & Harness & CapCut & Resolve & Premiere & All 15 \\
        \midrule
        Opus 5.5 & Claude Code & 0.17 $\to$ \textbf{0.38} & 0.31 $\to$ \textbf{0.41} & 0.29 $\to$ 0.30 & 0.26 $\to$ \textbf{0.36} \\
        GPT-6.2 Sol & Codex & 0.18 $\to$ 0.16 & 0.23 $\to$ \textbf{0.38} & 0.20 $\to$ \textbf{0.30} & 0.20 $\to$ \textbf{0.28} \\
        Muse Wonder & Claude Code & 0.17 $\to$ 0.20 & 0.31 $\to$ 0.17 & 0.18 $\to$ \textbf{0.29} & 0.22 $\to$ 0.22 \\
        \bottomrule
    \end{tabular}
    \vspace{4pt}
    \caption{Mean score GUI-only $\to$ GUI + CLI, with the CLI used to check work, on the same tasks with the same deadlines and graders. Bold: a gain of 0.07 or more. GUI-only: 3 runs per task; GUI + CLI: 3 runs per task. The two settings also ran on different days, so differences under about 0.05 are within run-to-run noise.}
    \label{tab:hybrid}
\end{table}

\textbf{The CLI helps the two faster agents.} With GUI + CLI, Opus 5.5 gains 0.10 on average and GPT-6.2 Sol gains 0.08; Muse Wonder is unchanged. Opus 5.5 improves on every CapCut task, by as much as 0.40 on one effects teaser. The CLI is not allowed to render video or write project files, so these gains are not from editing in code.

\textbf{The CLI supplies information that screenshots do not.} In their transcripts, agents use the CLI to transcribe speech with an open-source recognizer (faster-whisper), find beats in the music, measure loudness, and pull frames from their render to inspect. The clearest case is speech in Premiere, which in our setup had no built-in transcription. On its four tasks with speech every GUI + CLI run (100\%) transcribed the audio. On the two finishing tasks driven by speech, all three agents gained, by 0.09 to 0.20 averaged over the two tasks; on the one Premiere task without speech, scores moved by less than 0.05. A transcript and a loudness reading are a partial substitute for hearing the edit, but still not playback (Section~\ref{sec:craft}).

\textbf{Tools cost time.} Muse Wonder averaged about 90 minutes per run with GUI + CLI in Resolve and Premiere, against 26 to 39 minutes for the other two agents. In Resolve it ran out of time before delivering a render on 20\% of its runs, and its Resolve mean fell from 0.31 to 0.17. A CLI helps an agent that is fast enough to afford the extra checks. With three runs per task, this comparison is indicative.

\end{document}